\documentclass[
reprint,
amsmath,amssymb,
aps,pra,
bibnotes
]{revtex4-2}

\usepackage{graphicx}
\usepackage{dcolumn}
\usepackage{bm}
\usepackage{color}
\usepackage{comment}
\usepackage{braket} 
\usepackage[T1]{fontenc}

\usepackage{hyperref}
\hypersetup{
colorlinks=true,
citecolor=blue,
linkcolor=blue,
urlcolor=blue
}

\begin{document}

\preprint{APS/123-QED}

\title{
Anomalous reactive collision of spinor solitons
}

\author{Akihiro Kanjo$^{1}$}
\email{akihirokanjo@gmail.com}
\author{Hiromitsu Takeuchi$^{1,2}$}
\email{takeuchi@omu.ac.jp}
\affiliation{
$^1$ Department of Physics, Osaka Metropolitan University, 3-3-138 Sugimoto, Osaka 558-8585, Japan \\
$^2$ Nambu Yoichiro Institute of Theoretical and Experimental Physics (NITEP), Osaka Metropolitan University, 3-3-138 Sugimoto, Osaka 558-8585, Japan
}

\date{\today}


\begin{abstract}
We theoretically find an anomalously enhanced super-elastic collision in the polar phase of spin-1 Bose-Einstein condensates.
In the presence of a small positive quadratic Zeeman shift, the relative speed of spinor solitons can increase substantially after collision, even though their internal energies increase.
The collision dynamics of the spinor solitons can be described as a reactive process between pseudoparticles with distinct internal structures, accompanied by a change in particle species.
Our theoretical analysis shows that the transition of the soliton cores to excited states with different spin orders leads to the super-elastic collision owing to the negative inertial masses of the solitons.
\end{abstract}

\maketitle















{\it Introduction}---
In nonlinear systems, a soliton is a localized wave that behaves as a {\it pseudoparticle}, retaining its shape during propagation and even after collisions~\cite{Lamb1980a}.
Atomic Bose-Einstein condensates (BECs) have been ideal platforms for studying the fundamental properties of solitons, including dynamics and stability, owing to the high controllability~\cite{Pitaevskii2016a,Frantzeskakis2010a}.
In single-component or scalar BECs, dark solitons form a density hole accompanied by a $\pi$-phase jump of the wave function across the soliton core~\cite{Tsuzuki1971a,Burger1999a,Denschlag2000a}, and their dynamics is well-described as the motions of pseudoparticles~\cite{Frantzeskakis2010a,Busch2000a}.
In multicomponent BECs, vector solitons possess internal degrees of freedom localized at their cores~\cite{Manakov1974a}.
A typical example is a dark-bright soliton, in which a density dip in a component is filled by other components~\cite{Ohberg2001,Busch2001a,Becker2008a,Middelkamp2011a,Kevrekidis2016a}.

Spin-1 BECs support three-component vector solitons with spinor properties, known as spinor solitons, in different ground-state phases~\cite{Bersano2018a,Liu2020a,Lannig2020a,Chai2020a,Schmied2020a,Chai2021a,Katsimiga2021a,Yu2022a,Yu2022b,Deller2026a,Panagos2026a,Bai2026a}.
Spinor solitons possess ferromagnetic-spin or nematic-spin order locally in their cores or throughout the bulk, as determined by the spin-dependent effects such as spin interactions and Zeeman shifts~\cite{Ieda2004a,Uchiyama2006a}.
Recent advances in experimental techniques have enabled precise control of the quadratic Zeeman shift $q$ by microwave dressing~\cite{Gerbier2006a,Zhao2014a,Kang2017a,Kim2019a}, leading to the discovery of novel phenomena in spin-1 BECs, such as the formation of topological defects~\cite{Zhao2015a,Kang2019a,Yu2021a,Huh2025a} and the nonequilibrium phase transition dynamics~\cite{Kang2017a,Prufer2018a,Qiu2020a,Huh2024a,Huh2025a}.

A previous experiment revealed striking collision dynamics of spinor solitons arising from the multicomponent nature in the polar (P) phase of spin-1 BECs with easy-axis nematic-spin order~\cite{Lannig2020a}.
In $^{87}$Rb condensates with ferromagnetic interaction and positive $q$, a pair of bright-dark-bright solitons~\cite{Kevrekidis2016a} was generated by applying a spatially localized spin rotation.
Interestingly, they observed transitions between distinct soliton types with different energies and core structures~\cite{Liu2020a} upon the collision.
However, the spin-dependent effects were not the primary focus of their analysis, and the role of the spin degree of freedom in the observed dynamics remains unclear.
Although a recent study revealed the local interactions between two spinor solitons~\cite{Panagos2026a}, a fundamental understanding of how the core structures relate to the collisional properties is still lacking due to insufficient knowledge of the $q$ dependence of the soliton dynamics.

\begin{figure}[t]
\centering
\includegraphics[width=1.0\columnwidth]{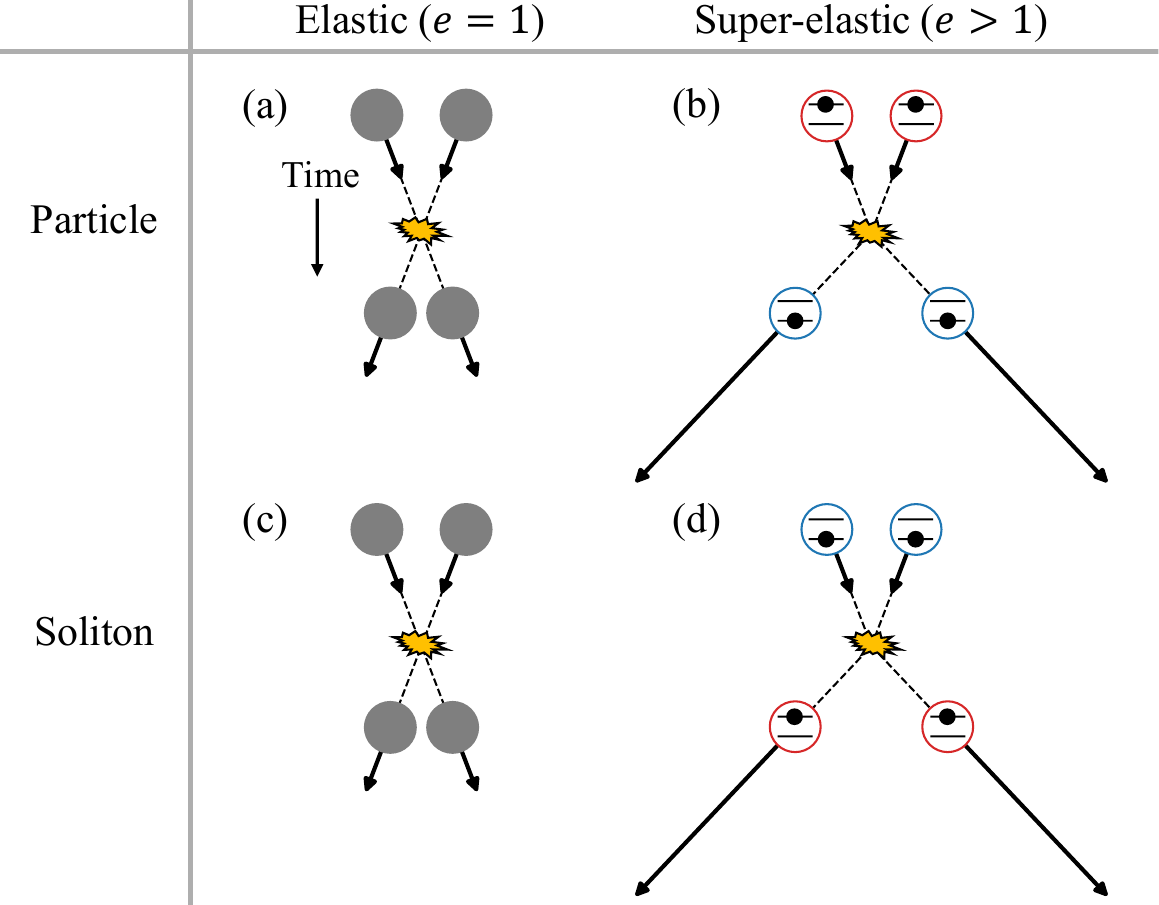}
\caption{
Schematic illustration of (a-c) intuitive and (d) counterintuitive collisions.
(a,c) Elastic collisions ($e=1$) of particles and solitons, respectively, with conservation of the total kinetic energy.
(b,d) Super-elastic collisions ($e>1$) arising from different energy-transfer processes.
In (b), the relative speed increases when the internal energies of the particles decrease. 
In (d), the relative speed increases even though the internal energies of the solitons increase.
Thermal dissipation and sound and light emission are neglected in all panels.
}
\label{fig:FIG1}
\end{figure}

In this Letter, we demonstrate an anomalously enhanced super-elastic collision of spinor solitons, termed an {\it anomalous reactive} collision, in the P phase of a spin-1 $^{87}$Rb condensate.
We investigate the collision dynamics of spinor solitons with two distinct core structures: broken-axisymmetry (BA) and antiferromagnetic (AF) cores~\cite{Liu2020a}.
In conventional cases~\cite{Marion2013a}, the coefficient of restitution ($e$) is equal to unity for elastic collisions [Fig.~\ref{fig:FIG1}(a)] but exceeds unity for super-elastic collisions due to a decrease in the total internal energy of particles [Fig.~\ref{fig:FIG1}(b)].
Our theoretical model describes spinor solitons as pseudoparticles with internal energies and effective masses.
While dark solitons undergo elastic collisions [Fig.~\ref{fig:FIG1}(c)], BA-core solitons can exhibit super-elastic collisions accompanied by a transition to AF-core solitons;
counterintuitively, the latter have higher internal energies and both solitons have negative masses [Fig.~\ref{fig:FIG1}(d)].
Remarkably, in this anomalous collision, $e$ increases with decreasing $q$, reflecting the development of the internal structure of spinor solitons.
In the pseudoparticle picture, the change in core structure corresponds to a change in particle species during a reactive collision, as in a molecular reaction~\cite{Levine2009a}.

{\it Single spinor solitons}---
A spin-1 BEC is described by the order parameter $\vec{\Psi}(\bm{r},t)=[\Psi_{+1}, \Psi_0, \Psi_{-1}]^T$ with the $\ket{m=0,\pm1}$ Zeeman component $\Psi_m$.
In the Gross-Pitaevskii (GP) model~\cite{Kawaguchi2012a}, the mean-field energy in the quasi-one-dimensional system is given by $E[\vec{\Psi}]=\int dx\,\mathcal{E}$ with $\mathcal{E}(\vec{\Psi})=(\hbar^2/2M)\sum_m|\partial_x\Psi_m|^2+V_\mathrm{ext}n+c_nn^2/2-\mu n+c_s\bm{s}^2/2-ps_z+q(|\Psi_{+1}|^2+|\Psi_{-1}|^2)$.
Here, $M$ is the atomic mass, $\mu>0$ the chemical potential, $p$ ($q$) the linear (quadratic) Zeeman shift, $V_\mathrm{ext}$ the external potential, $n=\sum_m|\Psi_m|^2$ the particle density, and $\bm{s}=[s_x,s_y,s_z]^T=\sum_{mm'}\Psi_m^*(\check{\bm{\sigma}})_{mm'}\Psi_{m'}$ the spin density with the spin-1 matrices $\check{\bm{\sigma}}$~\footnote{
The spin-1 matrices $\check{\bm{\sigma}}=[\check{\sigma}_x,\check{\sigma}_y,\check{\sigma}_z]^T$ are given by 
\begin{align*}
    \check{\sigma}_x &
    =\frac{1}{\sqrt{2}}
     \begin{bmatrix}
         0 & 1 & 0 \\
         1 & 0 & 1 \\
         0 & 1 & 0
     \end{bmatrix}, \quad 
    \check{\sigma}_y
    =\frac{i}{\sqrt{2}}
     \begin{bmatrix}
         0 & -1 & 0  \\
         1 &  0 & -1 \\
         0 &  1 & 0
     \end{bmatrix}, \\
    \check{\sigma}_z &=
    \begin{bmatrix}
        1 & 0 & 0 \\
        0 & 0 & 0 \\
        0 & 0 & -1
    \end{bmatrix}
\end{align*}
and the components of the spin density $\bm{s}=[s_x,s_y,s_z]^T$ are expressed as $s_x=\sqrt{2}\mathrm{Re}[(\Psi_{+1}+\Psi_{-1})\Psi_0^*]$, $s_y=\sqrt{2}\mathrm{Im}[(\Psi_{+1}-\Psi_{-1})^*\Psi_0]$, and $s_z=|\Psi_{+1}|^2-|\Psi_{-1}|^2$
}.
The constants $c_n>0$ and $c_s$ denote the strengths of the density and spin interactions, respectively.
In this study, we assume $^{87}$Rb condensates with the ferromagnetic interaction $c_s=-0.0046c_n<0$~\cite{Klausen2001a,Kempen2002a,Lannig2020a} and $p=0$.
For $q/\mu>2|c_s|/c_n$, the ground state in the P phase is $\vec{\Psi}_\mathrm{P}=[0,\sqrt{n_b}e^{i\theta_G},0]^T$ with the bulk density $n_b=\mu/c_n$. 
In the following, the global phase $\theta_G$ is ignored without loss of generality. 
Consequently, the time evolution of the system is described by the GP equations $i\hbar\partial_t\Psi_m=\frac{\delta\mathcal{E}}{\delta\Psi_m^*}$, written as
\begin{align}
    i\hbar\partial_t\Psi_0 
    =&\left[
      -\frac{\hbar^2}{2M}\partial_x^2 
      +V_\mathrm{ext}+(c_n+c_s)n-\mu
      \right]\Psi_0 \notag \\
    &-c_s|\Psi_0|^2\Psi_0 
     +2c_s\Psi_{+1}\Psi_{-1}\Psi_0^*, \label{eq:GPE1} \\ 
    i\hbar\partial_t\Psi_{\pm1}
    =&\left[
      -\frac{\hbar^2}{2M}\partial_x^2 
      +V_\mathrm{ext}+(c_n+c_s)n-\mu+q
      \right]\Psi_{\pm1} \notag  \\
    &-2c_s|\Psi_{\mp1}|^2\Psi_{\pm1} 
     +c_s\Psi_0^2\Psi_{\mp1}^*. \label{eq:GPE2}
\end{align}

Let us consider a stationary spinor soliton in a uniform condensate ($V_\mathrm{ext}=0$).
According to Ref.~\cite{Liu2020a}, BA-core and AF-core solitons are distinguished by the order parameter phase $\eta$, written as 
\begin{equation}
    \vec{\Psi}_\mathrm{single}(x)
    =\sqrt{n_b} 
     \begin{bmatrix}
         e^{-i\varphi} f_B(x) \\ 
         e^{i\eta} f_D(x) \\ 
         e^{i\varphi} f_B(x)
     \end{bmatrix} \ \  
     \begin{pmatrix}
         \eta=0:\ \mathrm{BA} \\
         \eta=\frac{\pi}{2}:\ \mathrm{AF}
     \end{pmatrix}
     \label{eq:single soliton}
\end{equation}
with real dimensionless functions $f_D$ and $f_B$ corresponding to dark and bright components, respectively.
A BA-core soliton $\vec{\Psi}_\mathrm{BA}$ [Eq.~\eqref{eq:single soliton} for $\eta=0$] exhibits a easy-plane ferromagnetic-spin order given by $\bm{s}=2\sqrt{2}n_bf_Df_B[\cos\varphi, \sin\varphi, 0]^T$ with a rotation angle $\varphi$ about the quantization axis.
For an AF-core soliton $\vec{\Psi}_\mathrm{AF}$ [Eq.~\eqref{eq:single soliton} for $\eta=\pi/2$], the spin density vanishes ($\bm{s}=0$) and thus there is a nematic-spin order described by a real vector, called a pseudo-director:
$\bm{d}=[d_x,d_y,d_z]^T=\sqrt{n_b}[\sqrt{2}f_B\cos(\varphi-\pi/2), \sqrt{2}f_B\sin(\varphi-\pi/2), f_D]^T$, defined by the order parameter $\bm{\Psi}=\bm{d}e^{i\pi/2}$ in the Cartesian representation~\cite{Ohmi1998a}.
We note that the total energy of this system depends on $\eta$ but not on $\varphi$.

We now focus on the small-$q$ regime, where the core structures of these solitons become well-developed.
The exact stationary solutions of Eqs.~\eqref{eq:GPE1} and \eqref{eq:GPE2} are given by $f_D(x)=\tanh(\sqrt{2}x/\xi_q)$ and $f_B(x)=(1/2-q/\mu)^{1/2}\mathrm{sech}(\sqrt{2}x/\xi_q) \ (0<q/\mu\leq1/2)$, corresponding to a BA-core soliton for $c_s=0$ and an AF-core soliton for arbitrary $c_s$~\cite{Matsushita2026a}.
Here, the core size is characterized by $\xi_q=\hbar/\sqrt{Mq}$.
For small $q$, both the core size and the populations of the bright components filling the core increase, forming a well-developed core.

\begin{figure}[b]
\centering
\includegraphics[width=1.0\columnwidth]{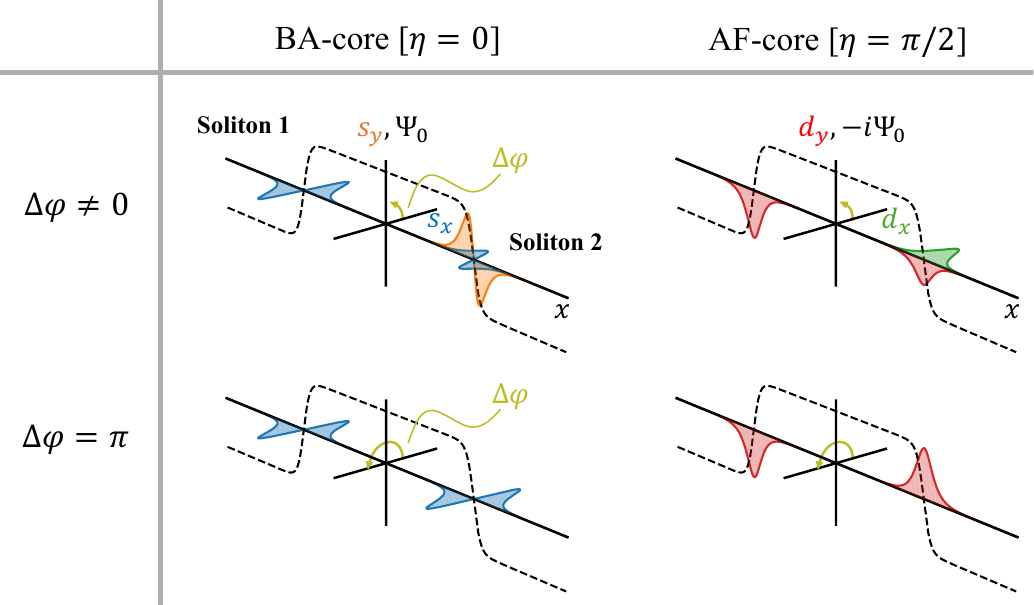}
\caption{
Schematic illustration of two spinor solitons [Eq.~\eqref{eq:soliton pair}].
For a pair of BA-core (AF-core) solitons, $\Delta\varphi$ corresponds to the local rotation angle of the spin density $\bm{s}$ (pseudo-director $\bm{d}$) of the soliton 2 about the quantization axis, chosen as the $x$-axis for visual clarity.
For a pair of BA-core (AF-core) solitons, black dashed curves represent the profiles of $\Psi_0$ ($d_z=-i\Psi_0$).
}
\label{fig:FIG2}
\end{figure}

\begin{figure*}[t]
\centering
\includegraphics[width=1.0\linewidth]{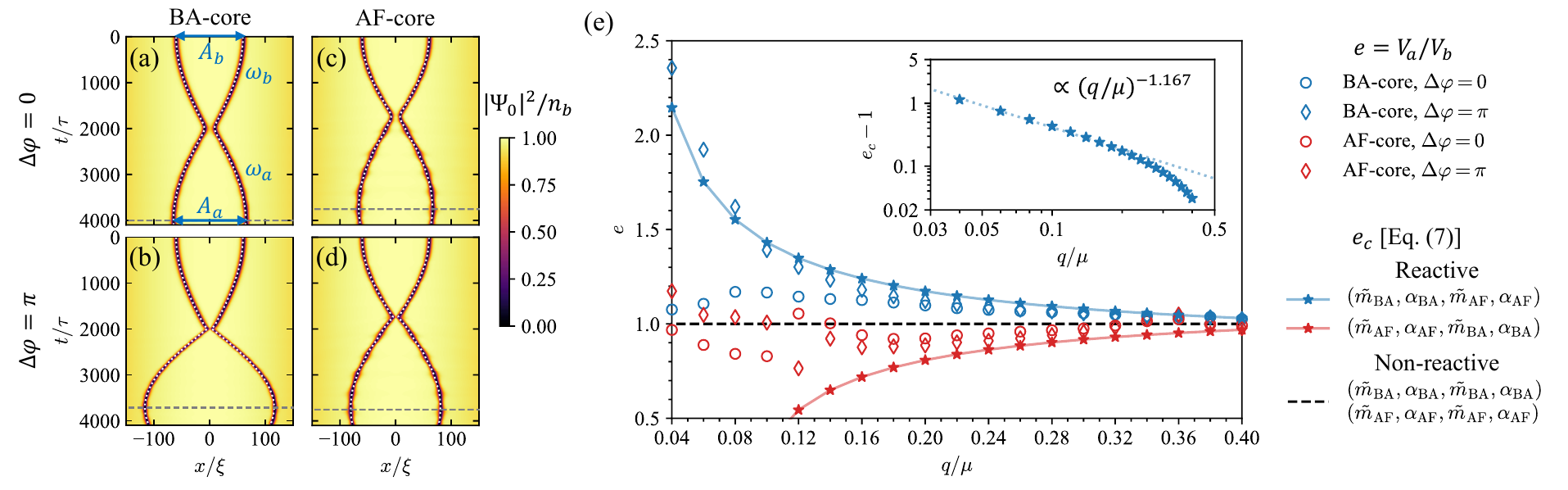}
\caption{
Collision dynamics of spinor solitons.
(a-d) Time evolution of the particle density $|\Psi_0|^2$ for $q/\mu=0.04$.
Panels (a,b) and (c,d) show collisions between BA-core and AF-core solitons, respectively, for $\Delta\varphi=0$ [(a,c)] and $\pi$ [(b,d)].
The condensation size is approximately $1000\xi$.
Trajectories $x_{c1}(t)$ and $x_{c2}(t)$ of the core centers are shown by white dotted curves, with initial positions $x_{c2}(0)=-x_{c1}(0)=A_b/2$ and $A_b=120.25\xi$.
Gray dashed lines indicate the time $t=t_a$ at which the soliton separation $|x_{c2}(t)-x_{c1}(t)|$ reaches its maximum value $A_a$ after the collision.
Frequencies $\omega_b$ and $\omega_a$ of the trajectories before and after the collision, respectively, are determined by fitting sinusoidal functions.
(e) The $q$ dependence of the coefficient of restitution $e$.
Open circles and diamonds represent the numerical results for $e=V_a/V_b$.
Filled stars and black dashed lines represent the critical value $e_c$ [Eq.~\eqref{eq:critical value}] for the four combinations of $(\tilde{m}_b,\alpha_b,\tilde{m}_a,\alpha_a)$.
The inset shows the $q$ dependence of $e_c$ corresponding to a reactive collision accompanied by a transition from BA-cores to AF-cores.
The dotted lines indicates a power law function $e_c=1+0.028(q/\mu)^{-1.167}$ obtained by fitting in the small-$q$ range $q/\mu\in[0.04,0.22]$.
}
\label{fig:FIG3}
\end{figure*}

{\it Two spinor solitons}---
To investigate collisions between two spinor solitons introduced above, we assume that a soliton separation $|x_{c2}-x_{c1}|$ is much larger than their core sizes $\approx\xi_q$.
Here, $x_{c1}$ and $x_{c2}$ denote positions of the core centers of the solitons.
Thus, ansatzes for stationary pairs of BA-core or AF-core solitons are given by
\begin{align}
    &\vec{\Psi}_\mathrm{pair}(x) \notag \\
    &=\sqrt{n_b}
     \begin{bmatrix}
         f_B(\zeta_1) + e^{-i\Delta\varphi}f_B(\zeta_2) \\ 
         e^{i\eta} f_D(\zeta_1) f_D(\zeta_2) \\ 
         f_B(\zeta_1) + e^{ i\Delta\varphi}f_B(\zeta_2)
     \end{bmatrix} \ \
     \begin{pmatrix}
         \eta=0:\ \mathrm{BA} \\
         \eta=\frac{\pi}{2}:\ \mathrm{AF}
     \end{pmatrix}
     \label{eq:soliton pair}
\end{align}
with $\zeta_1=x-x_{c1}$ and $\zeta_2=-(x-x_{c2})$.
As shown in Fig.~\ref{fig:FIG2}, $\Delta\varphi$ is the rotation angle of $\bm{s}$ or $\bm{d}$ for one soliton, and the total energy of the system is independent of $\Delta\varphi$.

By introducing a harmonic potential $V_\mathrm{ext}(x)=M\omega_\mathrm{trap}^2x^2/2$, stationary solitons are driven toward the center of the condensate. 
To elucidate the essential physics underlying collisions of well-defined spinor solitons shown in Fig.~\ref{fig:FIG2}, we need to reduce spatial variations in their cores induced by the external potential.
Therefore, we assume that the condensate is much larger than the soliton separation.
Then, the initial state is well approximated by Eq.~\eqref{eq:soliton pair} where $n_b$ is replaced by the Thomas-Fermi density profile $n_\mathrm{TF}(x) = \mathrm{max}[0,n_b\{1-V_\mathrm{ext}(x)/\mu\}]$~\cite{Pitaevskii2016a}.
Consequently, the collision dynamics is parametrized by $q/\mu$ and $\Delta\varphi\in(-\pi,\pi]$.

{\it Coefficient of restitution}---
We demonstrate that for $\Delta\varphi=\pi$ a pair of the well-developed BA-core solitons exhibit an anomalously enhanced super-elastic collision.
Figures~\ref{fig:FIG3}(a-d) show numerical results illustrating characteristic collision dynamics of four configurations, defined by the two soliton types (BA-core and AF-core) and the two rotation angles ($\Delta\varphi=0$ and $\pi$), for $q/\mu=0.04$ and initial positions $x_{c2}(0)=-x_{c1}(0)=A_b/2$~\footnote{
See Supplemental Material for the details on the numerical method.
}.
The trajectories of the core centers show that a pair of BA-core solitons for $\Delta\varphi=\pi$ [Fig.~\ref{fig:FIG3}(b)] is clearly distinct from the other configurations [Figs.~\ref{fig:FIG3}(a), (c), and (d)].
In the previous study~\cite{Lannig2020a}, the four configurations were not distinguished because they neglected the effects of the spin interaction $c_s$ and the phase $\eta$, and considered only $\Delta\varphi\in(-\pi/2,\pi/2]$.

To quantify the collisional properties, we calculate the coefficient of restitution $e=V_a/V_b$.
Here, $V_b\equiv A_b\omega_b$ and $V_a\equiv A_a\omega_a$ are the relative speeds of the solitons just before and just after the collision, respectively.
Amplitudes $A_{b,a}$ and frequencies $\omega_{b,a}$ characterize the sinusoidal trajectories of $x_{c1}(t)$ and $x_{c2}(t)$~\footnote{
In our numerical results, the values of $V_b$ are nearly equal for $\Delta\varphi=0$ and $\pi$.
In the following analysis, we use the values of $V_b$ obtained for $\Delta\varphi=0$.
See Supplemental Material for the details on the numerical data of $A_{b,a}$ and $\omega_{b,a}$.
}.
Figure~\ref{fig:FIG3}(e) shows that BA-core solitons for $\Delta\varphi=\pi$ exhibits a super-elastic collision ($e>1$), with $e$ increasing drastically as $q$ decreases, unlike in the other configurations.

Here, we have a question to be answered: what causes such an anomalously enhanced super-elastic collision of the well-developed BA-core solitons?
As shown below, the transition from the BA-cores to the AF-cores plays a crucial role to increase their speeds after the collision.

{\it Pseudoparticle model}---
To address the above question, we treat the solitons as pseudoparticles with internal degrees of freedom, following the framework developed for scalar BECs~\cite{Frantzeskakis2010a,Busch2000a}.
The key idea is that our system described by the spinor field can be effectively reduced to a pair of pseudoparticles, each with mass $\tilde{m}_i$ and internal energy $\alpha_i$, located at $x=x_{ci}(t) \ (i=1,2)$.
We define the internal energy as the soliton tension $\alpha_i[\vec{\Psi}_\mathrm{single}]=\int dx\, \{\mathcal{E}(\vec{\Psi}_\mathrm{single})-\mathcal{E}(\vec{\Psi}_\mathrm{P})\}$~\cite{Liu2020a}.
The soliton mass can be regarded as constant in the low-velocity regime considered here~\cite{Edmonds2016a}.

The conserved total energy $E_\mathrm{tot}\equiv E[\vec{\Psi}(x,0)]$ is decomposed as follows~\footnote{
See Supplemental Material for the details on the derivation of Eq.~\eqref{eq:model1}.
}:
\begin{equation}
    E_\mathrm{tot}
    =\sum_{i=1,2}
     ( \mathcal{K}_i(t) + \mathcal{V}_i(t) + \alpha_i )
     +E_\mathrm{GS}
     \label{eq:model1}
\end{equation}
with the ground state energy $E_\mathrm{GS}$ in a trapped system.
Since the trajectories shown in Figs.~\ref{fig:FIG3}(a-d) are consistent with simple harmonic motions, the kinetic and potential energies of the $i$th pseudoparticle are expressed as $\mathcal{K}_i=\tilde{m}_i\dot{x}_{ci}^2/2$ and $\mathcal{V}_i=\tilde{m}_ix_{ci}^2\omega_i^2/2$, respectively.
Here, the center of mass of the condensate remains at rest.
Therefore, for identical pseudoparticles ($\tilde{m}_1=\tilde{m}_2\equiv\tilde{m}$, $\alpha_1=\alpha_2\equiv\alpha$, and $\omega_1=\omega_2\equiv\omega$), Eq.~\eqref{eq:model1} reduces to 
\begin{equation}
    E_\mathrm{tot}
    =\frac{\tilde{\mu}}{2}
     ( \dot{X}^2(t)+X^2(t)\omega^2 )
     +2\alpha+E_\mathrm{GS}
     \label{eq:model2}
\end{equation}
with relative coordinate $X(t)=x_{c2}-x_{c1}$ and reduced mass $\tilde{\mu}=\tilde{m}/2$.

\begin{figure}[t]
\centering
\includegraphics[width=1.0\columnwidth]{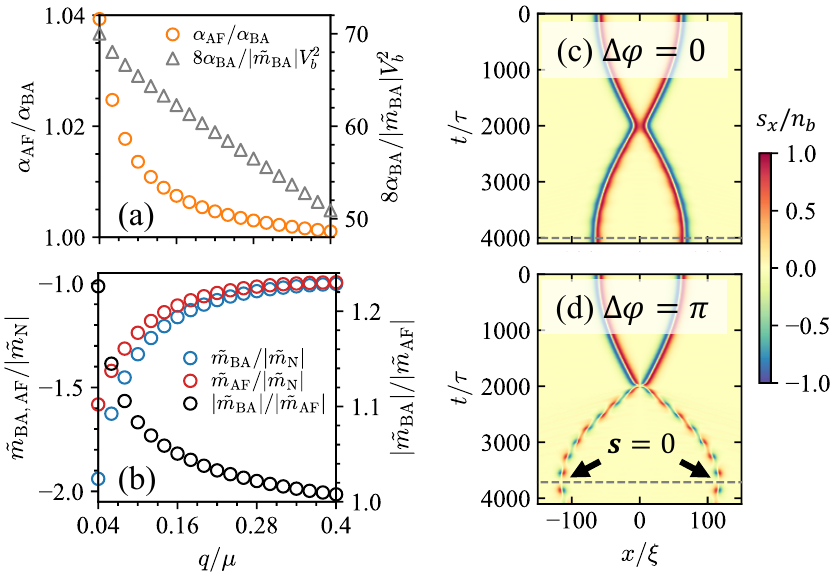}
\caption{
The $q$ dependence of the ratios of (a) the internal energies $\alpha_\mathrm{BA,AF}$ and (b) the soliton masses $\tilde{m}_\mathrm{BA,AF}$ (open circles).
$\tilde{m}_\mathrm{N}=-4Mn_b\xi$ is the mass of a normal core soliton (dark soliton)~\cite{Pitaevskii2016a}.
The open triangles represent the dimensionless factor appearing in Eq.~\eqref{eq:critical value}, evaluated using $V_b$ obtained from the collision between BA-core solitons.
(c,d) Time evolution of the spin density $s_x$ for $q/\mu=0.04$.
Panels (c) and (d) show collisions between BA-core solitons for $\Delta\varphi=0$ and $\pi$, respectively.
Corresponding time evolutions of the particle density $|\Psi_0|^2$ are shown in Figs.~\ref{fig:FIG3}(a) and (b).
}
\label{fig:FIG4}
\end{figure}

{\it Negative soliton mass}---
Based on the above model, BA-core and AF-core solitons can be regarded as pseudoparticles with distinct internal energies and negative masses.
As shown in Fig.~\ref{fig:FIG4}(a), the internal energy  of a BA-core soliton $\alpha_\mathrm{BA}\equiv\alpha[\vec{\Psi}_\mathrm{BA}]$ is smaller than that of an AF-core soliton $\alpha_\mathrm{AF}\equiv\alpha[\vec{\Psi}_\mathrm{AF}]=(4/3)\mu n_b\xi(2q/\mu)^{1/2}(3/2-q/\mu)$~\footnote{
See Supplemental Material for the details on the exact solution of the internal energy of an AF-core solitons.
}, consistent with Ref.~\cite{Liu2020a}.
Just before the collision, substituting $\dot{X}=-V_b$ and $X=0$ into Eq.~\eqref{eq:model2} yields $\tilde{m}=4(E_\mathrm{tot}-E_\mathrm{GS}-2\alpha)/V_b^2$.
Using $E_\mathrm{GS}$, $\alpha=\alpha_\mathrm{BA}$ ($\alpha_\mathrm{AF}$), and $E_\mathrm{tot}$ and $V_b$ obtained from the numerical simulations for BA-core (AF-core) solitons, we calculate the mass of a BA-core (AF-core) soliton $\tilde{m}=\tilde{m}_\mathrm{BA}$ ($\tilde{m}_\mathrm{AF}$).
Figure~\ref{fig:FIG4}(b) shows that both $\tilde{m}_\mathrm{BA}$ and $\tilde{m}_\mathrm{AF}$ are negative and approach the mass of a dark soliton for large $q$.
As $q$ decreases, $|\tilde{m}_\mathrm{BA}|$, $|\tilde{m}_\mathrm{AF}|$, and their ratio $|\tilde{m}_\mathrm{BA}|/|\tilde{m}_\mathrm{AF}|$ all increase.

According to the understanding of dark solitons~\cite{Pelinovsky2005a,Scott2012a,Pawlowski2015a,Jezek2016a,van2018a}, super-elastic collisions can arise from phonon emission.
Owing to the negative soliton mass, the energy dissipated via the emission is compensated by additional (negative) kinetic energy, leading to an increase in the soliton speeds.
However, this picture does not account for the internal structure of the soliton cores and thus needs to be extended to explain our results.

{\it Transition of the core structures}---
We demonstrate that the super-elastic collision occurs due to the transition from the BA-cores to the AF-cores without phonon emission.
From Eq.~\eqref{eq:model2}, the energy change between the states just before and just after the collision is expressed as $\Delta E=(\tilde{m}_aV_a^2 - \tilde{m}_bV_b^2)/4 + 2(\alpha_a - \alpha_b)$ with the indices $b$ and $a$ denoting quantities before and after the collision, respectively.
In the absence of energy dissipation, solving $\Delta E=0$ for $e=V_a/V_b \ (\geq0)$ yields $e=e_c(q)$ with the critical value 
\begin{equation}
    e_c(q) \equiv 
    \sqrt{
    \mathrm{max}
    \left[
    \frac{|\tilde{m}_b|}{|\tilde{m}_a|}
    \left\{
    1 + \frac{8\alpha_b}{|\tilde{m}_b|V_b^2}
    \left(
    \frac{\alpha_a}{\alpha_b}-1
    \right)
    \right\},0
    \right]
    }
    \label{eq:critical value},
\end{equation}
above which the dissipation occurs ($\Delta E<0$).
Both $\tilde{m}_b$ and $\tilde{m}_a$ are considered to be negative.

For $(\tilde{m}_b,\alpha_b,\tilde{m}_a,\alpha_a)=(\tilde{m}_\mathrm{BA},\alpha_\mathrm{BA},\tilde{m}_\mathrm{AF},\alpha_\mathrm{AF})$, the resulting $e_c$ characterizes a reactive collision involving a change in ``particles species'' from BA-core to AF-core solitons.
Figures~\ref{fig:FIG4}(a) and (b) show that both $\alpha_\mathrm{AF}/\alpha_\mathrm{BA}$ and $|\tilde{m}_\mathrm{BA}|/|\tilde{m}_\mathrm{AF}|$ exceed unity and that the factor $8\alpha_\mathrm{BA}/|\tilde{m}_\mathrm{BA}|V_b^2\gtrsim10$ increases with decreasing $q$.
As a result, $e_c$ exceeds unity and is found to exhibit a power law increase for small $q$ [see Fig.~\ref{fig:FIG3}(e) and the inset].
As schematically shown in Fig.~\ref{fig:FIG1}(d), the excitation of the soliton cores leads to a super-elastic collision because of the negative soliton mass.

Remarkably, the corresponding plots of $e_c$ (blue stars) agree well with the numerical results of $e$ (blue diamonds).
This provides evidence for the occurrence of the anomalous reactive collisions described above.
Further evidence for this interpretation is as follows.
As shown in Figs.~\ref{fig:FIG4}(c) and (d), the BA-cores with the easy-plane ferromagnetic-spin order $\bm{s}=[s_x,0,0]^T$ are preserved for $\Delta\varphi=0$, whereas they break down for $\Delta\varphi=\pi$, giving rise to the nematic-spin order with $\bm{s}=0$.
We emphasize that the total mass increases, suggesting a {\it relativistic} collision by analogy with nuclear reactions, in which a decrease in the total rest mass leads to an increase in kinetic energy~\cite{Bodo2006a}.

Furthermore, Fig.~\ref{fig:FIG3}(e) shows $e_c$ for the three other combinations of $(\tilde{m}_b,\alpha_b,\tilde{m}_a,\alpha_a)$ corresponding to reactive and non-reactive collisions.
All the values of $e_c$ are less than or equal to unity, and are not in good agreement with the numerical results for $e$.
This indicates that phonon emission plays a more significant role than in these collision processes.

{\it Summary and discussion}---
We theoretically found an anomalous reactive collision of spinor solitons [Fig.~\ref{fig:FIG1}(d)], reflecting their well-developed core structures for small $q$.
The pseudoparticle model revealed that BA-core and AF-core solitons possess different masses $\tilde{m}_\mathrm{BA,AF}$ and internal energies $\alpha_\mathrm{BA,AF}$ [Figs.~\ref{fig:FIG4}(a) and (b)].
Owing to the negative soliton masses, the excitation of the BA-cores into the AF-cores provides extra (negative) kinetic energy, leading to an increase in the relative speed of the solitons.
The coefficient of restitution is well-described by $e_c(q)$, which increases with decreasing $q$ and shows good agreement with the numerical results [Fig.~\ref{fig:FIG3}(e)].

Finally, we discuss our results in the context of previous studies.
In the previous experiment~\cite{Lannig2020a}, the quadratic Zeeman shift is estimated to be $q/\mu\approx0.1$.
The anomalous reactive collision with $e\approx e_c(0.1\mu)=1.391$ may be observable under these experimental conditions.
In the numerical study~\cite{Panagos2026a}, the collision of two BA-core solitons was investigated for $q/\mu=0.08$ and $\Delta\varphi=\pi$.
After the collision, the mean value of the population of the bright components $N_{+1}+N_{-1}=\int dx\,(|\Psi_{+1}|^2 + |\Psi_{-1}|^2)$ decreases, implying a transition to AF-core solitons.
The coefficient of restitution, which is accessible through precise tracking of the density dips~\cite{Stellmer2008a,Farolfi2020a,Deller2026a}, provides an experimental signature of the core transition without direct measurements of the spin density.


\vskip\baselineskip
{\it Acknowledgements}---
A. K. is supported by JST SPRING, Grant Number JPMJSP2139.
H. T. is supported by JSPS KAKENHI Grants No. JP23K20228, and No. JP26K00640; and JST, PRESTO (Japan) Grant No. JPMJPR23O5.

\vskip\baselineskip
{\it Data availability}---
The data that support the findings of this article are not publicly available upon publication because it is not technically feasible and/or the cost of preparing, depositing, and hosting the data would be prohibitive within the scope of this research project.
The data are available from the authors upon reasonable request.

\bibliography{reference}

@book{Marion2013a,
  title={{Classical dynamics of particles and systems}},
  author={Marion, Jerry B},
  year={2004},
  publisher={Brooks/Cole},
  address={Belmont},
  edition={5}
}

@book{Lamb1980a,
  title={{Elements of Soliton Theory}},
  author={Lamb, G.L.},
  isbn={9780471045595},
  lccn={80013373},
  year={1980},
  publisher={Wiley-Interscience, New York}
}

@book{Levine2009a,
  title={{Molecular reaction dynamics}},
  author={Levine, Raphael D},
  year={2009},
  publisher={Cambridge university press},
  address = {Cambridge}
}

@article{Frantzeskakis2010a,
  title={{Dark solitons in atomic Bose--Einstein condensates: from theory to experiments}},
  author={Frantzeskakis, Dimitri J},
  journal={Journal of Physics A: mathematical and theoretical},
  volume={43},
  number={21},
  pages={213001},
  year={2010},
  doi={10.1088/1751-8113/43/21/213001},
  url={https://iopscience.iop.org/article/10.1088/1751-8113/43/21/213001}
}

@article{Kevrekidis2016a,
  title={{Solitons in coupled nonlinear Schr{\"o}dinger models: a survey of recent developments}},
  author={Kevrekidis, PG and Frantzeskakis, DJ},
  journal={Reviews in Physics},
  volume={1},
  pages={140--153},
  year={2016},
  publisher={Elsevier},
  doi={10.1016/j.revip.2016.07.002},
  url={https://doi.org/10.1016/j.revip.2016.07.002}
}

@article{Tsuzuki1971a,
  title={{Nonlinear waves in the Pitaevskii-Gross equation}},
  author={Tsuzuki, Toshio},
  journal={Journal of Low Temperature Physics},
  volume={4},
  number={4},
  pages={441--457},
  year={1971},
  publisher={Springer},
  doi={10.1007/BF00628744},
  url={https://doi.org/10.1007/BF00628744}
}

@article{Burger1999a,
  title = {{Dark Solitons in Bose-Einstein Condensates}},
  author = {Burger, S. and Bongs, K. and Dettmer, S. and Ertmer, W. and Sengstock, K. and Sanpera, A. and Shlyapnikov, G. V. and Lewenstein, M.},
  journal = {Phys. Rev. Lett.},
  volume = {83},
  issue = {25},
  pages = {5198--5201},
  numpages = {0},
  year = {1999},
  month = {Dec},
  publisher = {American Physical Society},
  doi = {10.1103/PhysRevLett.83.5198},
  url = {https://link.aps.org/doi/10.1103/PhysRevLett.83.5198}
}

@article{Denschlag2000a,
  author = {J. Denschlag  and J. E. Simsarian  and D. L. Feder  and Charles W. Clark  and L. A. Collins  and J. Cubizolles  and L. Deng  and E. W. Hagley  and K. Helmerson  and W. P. Reinhardt  and S. L. Rolston  and B. I. Schneider  and W. D. Phillips },
  title = {{Generating Solitons by Phase Engineering of a Bose-Einstein Condensate}},
  journal = {Science},
  volume = {287},
  number = {5450},
  pages = {97-101},
  year = {2000},
  doi = {10.1126/science.287.5450.97},
  URL = {https://www.science.org/doi/abs/10.1126/science.287.5450.97},
}

@article{Ohberg2001,
  title = {{Dark Solitons in a Two-Component Bose-Einstein Condensate}},
  author = {{\"O}hberg, P. and Santos, L.},
  journal = {Phys. Rev. Lett.},
  volume = {86},
  issue = {14},
  pages = {2918--2921},
  numpages = {0},
  year = {2001},
  month = {Apr},
  publisher = {American Physical Society},
  doi = {10.1103/PhysRevLett.86.2918},
  url = {https://link.aps.org/doi/10.1103/PhysRevLett.86.2918}
}

@article{Busch2001a,
  title = {{Dark-Bright Solitons in Inhomogeneous Bose-Einstein Condensates}},
  author = {Busch, Th. and Anglin, J. R.},
  journal = {Phys. Rev. Lett.},
  volume = {87},
  issue = {1},
  pages = {010401},
  numpages = {4},
  year = {2001},
  month = {Jun},
  publisher = {American Physical Society},
  doi = {10.1103/PhysRevLett.87.010401},
  url = {https://link.aps.org/doi/10.1103/PhysRevLett.87.010401}
}

@article{Becker2008a,
  title={{Oscillations and interactions of dark and dark--bright solitons in Bose--Einstein condensates}},
  author={Becker, Christoph and Stellmer, Simon and Soltan-Panahi, Parvis and D{\"o}rscher, S{\"o}ren and Baumert, Mathis and Richter, Eva-Maria and Kronj{\"a}ger, Jochen and Bongs, Kai and Sengstock, Klaus},
  journal={Nature Physics},
  volume={4},
  number={6},
  pages={496--501},
  year={2008},
  publisher={Nature Publishing Group UK, London},
  doi={10.1038/nphys962},
  url={https://doi.org/10.1038/nphys962}
}

@article{Middelkamp2011a,
  title={{Dynamics of dark--bright solitons in cigar-shaped Bose--Einstein condensates}},
  author={Middelkamp, S and Chang, JJ and Hamner, C and Carretero-Gonz{\'a}lez, R and Kevrekidis, PG and Achilleos, V and Frantzeskakis, DJ and Schmelcher, P and Engels, P},
  journal={Physics Letters A},
  volume={375},
  number={3},
  pages={642--646},
  year={2011},
  publisher={Elsevier},
  doi={10.1016/j.physleta.2010.11.025},
  url={https://doi.org/10.1016/j.physleta.2010.11.025}
}

@article{Farolfi2020a,
  title = {{Observation of Magnetic Solitons in Two-Component Bose-Einstein Condensates}},
  author = {Farolfi, A. and Trypogeorgos, D. and Mordini, C. and Lamporesi, G. and Ferrari, G.},
  journal = {Phys. Rev. Lett.},
  volume = {125},
  issue = {3},
  pages = {030401},
  numpages = {5},
  year = {2020},
  month = {Jul},
  publisher = {American Physical Society},
  doi = {10.1103/PhysRevLett.125.030401},
  url = {https://link.aps.org/doi/10.1103/PhysRevLett.125.030401}
}

@article{Chai2020a,
  title = {{Magnetic Solitons in a Spin-1 Bose-Einstein Condensate}},
  author = {Chai, X. and Lao, D. and Fujimoto, Kazuya and Hamazaki, Ryusuke and Ueda, Masahito and Raman, C.},
  journal = {Phys. Rev. Lett.},
  volume = {125},
  issue = {3},
  pages = {030402},
  numpages = {6},
  year = {2020},
  month = {Jul},
  publisher = {American Physical Society},
  doi = {10.1103/PhysRevLett.125.030402},
  url = {https://link.aps.org/doi/10.1103/PhysRevLett.125.030402}
}

@article{Chai2021a,
  title = {{Magnetic soliton: From two to three components with SO(3) symmetry}},
  author = {Chai, Xiao and Lao, Di and Fujimoto, Kazuya and Raman, Chandra},
  journal = {Phys. Rev. Res.},
  volume = {3},
  issue = {1},
  pages = {L012003},
  numpages = {6},
  year = {2021},
  month = {Jan},
  publisher = {American Physical Society},
  doi = {10.1103/PhysRevResearch.3.L012003},
  url = {https://link.aps.org/doi/10.1103/PhysRevResearch.3.L012003}
}

@article{Ieda2004a,
  title = {{Exact Analysis of Soliton Dynamics in Spinor Bose-Einstein Condensates}},
  author = {Ieda, Jun'ichi and Miyakawa, Takahiko and Wadati, Miki},
  journal = {Phys. Rev. Lett.},
  volume = {93},
  issue = {19},
  pages = {194102},
  numpages = {4},
  year = {2004},
  month = {Nov},
  publisher = {American Physical Society},
  doi = {10.1103/PhysRevLett.93.194102},
  url = {https://link.aps.org/doi/10.1103/PhysRevLett.93.194102}
}

@article{Uchiyama2006a,
  title={{Dark solitons in F= 1 spinor Bose--Einstein condensate}},
  author={Uchiyama, Masaru and Ieda, Jun’ichi and Wadati, Miki},
  journal={Journal of the Physical Society of Japan},
  volume={75},
  number={6},
  pages={064002--064002},
  year={2006},
  publisher={The Physical Society of Japan},
  doi={10.1143/JPSJ.75.064002},
  url={https://doi.org/10.1143/JPSJ.75.064002}
}

@article{Bersano2018a,
  title = {{Three-Component Soliton States in Spinor $F=1$ Bose-Einstein Condensates}},
  author = {Bersano, T. M. and Gokhroo, V. and Khamehchi, M. A. and D'Ambroise, J. and Frantzeskakis, D. J. and Engels, P. and Kevrekidis, P. G.},
  journal = {Phys. Rev. Lett.},
  volume = {120},
  issue = {6},
  pages = {063202},
  numpages = {6},
  year = {2018},
  month = {Feb},
  publisher = {American Physical Society},
  doi = {10.1103/PhysRevLett.120.063202},
  url = {https://link.aps.org/doi/10.1103/PhysRevLett.120.063202}
}

@article{Lannig2020a,
  title = {{Collisions of three-component vector solitons in Bose-Einstein condensates}},
  author = {Lannig, Stefan and Schmied, Christian-Marcel and Pr\"ufer, Maximilian and Kunkel, Philipp and Strohmaier, Robin and Strobel, Helmut and Gasenzer, Thomas and Kevrekidis, Panayotis G. and Oberthaler, Markus K.},
  journal = {Phys. Rev. Lett.},
  volume = {125},
  issue = {17},
  pages = {170401},
  numpages = {5},
  year = {2020},
  month = {Oct},
  publisher = {American Physical Society},
  doi = {10.1103/PhysRevLett.125.170401},
  url = {https://link.aps.org/doi/10.1103/PhysRevLett.125.170401}
}

@article{Schmied2020a,
  title = {{Dark-antidark spinor solitons in spin-1 Bose gases}},
  author = {Schmied, C.-M. and Kevrekidis, P. G.},
  journal = {Phys. Rev. A},
  volume = {102},
  issue = {5},
  pages = {053323},
  numpages = {12},
  year = {2020},
  month = {Nov},
  publisher = {American Physical Society},
  doi = {10.1103/PhysRevA.102.053323},
  url = {https://link.aps.org/doi/10.1103/PhysRevA.102.053323}
}

@article{Katsimiga2021a,
  title={Phase diagram, stability and magnetic properties of nonlinear excitations in spinor Bose--Einstein condensates},
  author={Katsimiga, GC and Mistakidis, Simeon I and Schmelcher, P and Kevrekidis, PG},
  journal={New Journal of Physics},
  volume={23},
  number={1},
  pages={013015},
  year={2021},
  publisher={IOP Publishing},
  doi={10.1088/1367-2630/abd27c},
  url={https://iopscience.iop.org/article/10.1088/1367-2630/abd27c}
}

@article{Panagos2026a,
  title = {{Spin-mixing-induced dynamics of spinor solitons in $F=1$ Bose-Einstein condensates}},
  author = {Panagos, T. and Romero-Ros, A. and Katsimiga, G. C. and Schmelcher, P. and Kevrekidis, P. G.},
  journal = {APS Open Sci.},
  volume = {1},
  pages = {000134},
  numpages = {16},
  year = {2026},
  month = {Sep},
  publisher = {American Physical Society},
  doi = {10.1103/dnr9-14nd},
  url = {https://link.aps.org/doi/10.1103/dnr9-14nd}
}

@article{Deller2026a,
  title = {{Observation of sine-Gordon-like solitons in a spinor Bose-Einstein condensate}},
  author = {Deller, Yannick and Schmutz, Alexander and Sch\"afer, Raphael and Flamm, Alexander and Schmitt, Florian and Siovitz, Ido and Gasenzer, Thomas and Kevrekidis, Panayotis G. and Strobel, Helmut and Oberthaler, Markus K.},
  journal = {Phys. Rev. Lett.},
  volume = {137},
  issue = {5},
  pages = {053401},
  numpages = {6},
  year = {2026},
  month = {Jul},
  publisher = {American Physical Society},
  doi = {10.1103/bpl2-y7ls},
  url = {https://link.aps.org/doi/10.1103/bpl2-y7ls}
}

@article{Yu2022a,
  title = {{Propagating Ferrodark Solitons in a Superfluid: Exact Solutions and Anomalous Dynamics}},
  author = {Yu, Xiaoquan and Blakie, P. B.},
  journal = {Phys. Rev. Lett.},
  volume = {128},
  issue = {12},
  pages = {125301},
  numpages = {6},
  year = {2022},
  month = {Mar},
  publisher = {American Physical Society},
  doi = {10.1103/PhysRevLett.128.125301},
  url = {https://link.aps.org/doi/10.1103/PhysRevLett.128.125301}
}

@article{Yu2022b,
  title = {{Core structure of static ferrodark solitons in a spin-1 Bose-Einstein condensate}},
  author = {Yu, Xiaoquan and Blakie, P. B.},
  journal = {Phys. Rev. Res.},
  volume = {4},
  issue = {3},
  pages = {033056},
  numpages = {11},
  year = {2022},
  month = {Jul},
  publisher = {American Physical Society},
  doi = {10.1103/PhysRevResearch.4.033056},
  url = {https://link.aps.org/doi/10.1103/PhysRevResearch.4.033056}
}

@article{Bai2026a,
  title = {{Ferrodark soliton collisions: Breather formation, pair reproduction, and spin-mass separation}},
  author = {Bai, Yixiu and Biguo, Jiangnan and Yu, Xiaoquan},
  journal = {Phys. Rev. A},
  volume = {113},
  issue = {2},
  pages = {023313},
  numpages = {9},
  year = {2026},
  month = {Feb},
  publisher = {American Physical Society},
  doi = {10.1103/vkkd-qy61},
  url = {https://link.aps.org/doi/10.1103/vkkd-qy61}
}

@article{Klausen2001a,
  title = {{Nature of spinor Bose-Einstein condensates in rubidium}},
  author = {Klausen, Nille N. and Bohn, John L. and Greene, Chris H.},
  journal = {Phys. Rev. A},
  volume = {64},
  issue = {5},
  pages = {053602},
  numpages = {5},
  year = {2001},
  month = {Oct},
  publisher = {American Physical Society},
  doi = {10.1103/PhysRevA.64.053602},
  url = {https://link.aps.org/doi/10.1103/PhysRevA.64.053602}
}

@article{Kempen2002a,
  title = {{Interisotope determination of ultracold rubidium interactions from three high-precision experiments}},
  author = {van Kempen, E. G. M. and Kokkelmans, S. J. J. M. F. and Heinzen, D. J. and Verhaar, B. J.},
  journal = {Phys. Rev. Lett.},
  volume = {88},
  issue = {9},
  pages = {093201},
  numpages = {4},
  year = {2002},
  month = {Feb},
  publisher = {American Physical Society},
  doi = {10.1103/PhysRevLett.88.093201},
  url = {https://link.aps.org/doi/10.1103/PhysRevLett.88.093201}
}

@article{Ohmi1998a,
  title={{Bose-Einstein condensation with internal degrees of freedom in alkali atom gases}},
  author={Ohmi, Tetsuo and Machida, Kazushige},
  journal={J. Phys. Soc. Jpn.},
  volume={67},
  number={6},
  pages={1822--1825},
  year={1998},
  publisher={The Physical Society of Japan},
  doi={10.1143/JPSJ.67.1822},
  url={https://journals.jps.jp/doi/10.1143/JPSJ.67.1822}
}

@article{Gerbier2006a,
  title = {{Resonant control of spin dynamics in ultracold quantum gases by microwave dressing}},
  author = {Gerbier, Fabrice and Widera, Artur and F\"olling, Simon and Mandel, Olaf and Bloch, Immanuel},
  journal = {Phys. Rev. A},
  volume = {73},
  issue = {4},
  pages = {041602(R)},
  numpages = {4},
  year = {2006},
  month = {Apr},
  publisher = {American Physical Society},
  doi = {10.1103/PhysRevA.73.041602},
  url = {https://link.aps.org/doi/10.1103/PhysRevA.73.041602}
}

@article{Zhao2014a,
  title = {{Dynamics in spinor condensates tuned by a microwave dressing field}},
  author = {Zhao, L. and Jiang, J. and Tang, T. and Webb, M. and Liu, Y.},
  journal = {Phys. Rev. A},
  volume = {89},
  issue = {2},
  pages = {023608},
  numpages = {5},
  year = {2014},
  month = {Feb},
  publisher = {American Physical Society},
  doi = {10.1103/PhysRevA.89.023608},
  url = {https://link.aps.org/doi/10.1103/PhysRevA.89.023608}
}

@article{Kang2017a,
  title = {{Emergence and scaling of spin turbulence in quenched antiferromagnetic spinor Bose-Einstein condensates}},
  author = {Kang, Seji and Seo, Sang Won and Kim, Joon Hyun and Shin, Y.},
  journal = {Phys. Rev. A},
  volume = {95},
  issue = {5},
  pages = {053638},
  numpages = {8},
  year = {2017},
  month = {May},
  publisher = {American Physical Society},
  doi = {10.1103/PhysRevA.95.053638},
  url = {https://link.aps.org/doi/10.1103/PhysRevA.95.053638}
}

@article{Kim2019a,
  title = {{Metastable hard-axis polar state of a spinor Bose-Einstein condensate under a magnetic field gradient}},
  author = {Kim, Joon Hyun and Hong, Deokhwa and Kang, Seji and Shin, Y.},
  journal = {Phys. Rev. A},
  volume = {99},
  issue = {2},
  pages = {023606},
  numpages = {8},
  year = {2019},
  month = {Feb},
  publisher = {American Physical Society},
  doi = {10.1103/PhysRevA.99.023606},
  url = {https://link.aps.org/doi/10.1103/PhysRevA.99.023606}
}

@article{Zhao2015a,
  title = {{Topological defects and inhomogeneous spin patterns induced by the quadratic Zeeman effect in spin-1 Bose-Einstein condensates}},
  author = {Zhao, Dun and Song, Shu-Wei and Wen, Lin and Li, Zai-Dong and Luo, Hong-Gang and Liu, Wu-Ming},
  journal = {Phys. Rev. A},
  volume = {91},
  issue = {1},
  pages = {013619},
  numpages = {9},
  year = {2015},
  month = {Jan},
  publisher = {American Physical Society},
  doi = {10.1103/PhysRevA.91.013619},
  url = {https://link.aps.org/doi/10.1103/PhysRevA.91.013619}
}

@article{Prufer2018a,
  title={{Observation of universal dynamics in a spinor Bose gas far from equilibrium}},
  author={Pr{\"u}fer, Maximilian and Kunkel, Philipp and Strobel, Helmut and Lannig, Stefan and Linnemann, Daniel and Schmied, Christian-Marcel and Berges, J{\"u}rgen and Gasenzer, Thomas and Oberthaler, Markus K},
  journal={Nature},
  volume={563},
  number={7730},
  pages={217--220},
  year={2018},
  publisher={Nature Publishing Group UK, London},
  doi={10.1038/s41586-018-0659-0},
  url={https://doi.org/10.1038/s41586-018-0659-0}
}

@article{Qiu2020a,
  author={Qiu, L.-Y. and Liang, H.-Y. and Yang, Y.-B. and Yang, H.-X. and Tian, T. and Xu, Y. and Duan, L.-M.},
  title = {{Observation of generalized Kibble-Zurek mechanism across a first-order   quantum phase transition in a spinor condensate}},
  journal = {Science Advances},
  volume = {6},
  number = {21},
  pages = {eaba7292},
  year = {2020},
  doi = {10.1126/sciadv.aba7292},
  URL = {https://www.science.org/doi/abs/10.1126/sciadv.aba7292},
}

@article{Busch2000a,
  title = {{Motion of Dark Solitons in Trapped Bose-Einstein Condensates}},
  author = {Busch, Th. and Anglin, J. R.},
  journal = {Phys. Rev. Lett.},
  volume = {84},
  issue = {11},
  pages = {2298--2301},
  numpages = {0},
  year = {2000},
  month = {Mar},
  publisher = {American Physical Society},
  doi = {10.1103/PhysRevLett.84.2298},
  url = {https://link.aps.org/doi/10.1103/PhysRevLett.84.2298}
}

@article{Edmonds2016a,
  title = {{Exploring the stability and dynamics of dipolar matter-wave dark solitons}},
  author = {Edmonds, M. J. and Bland, T. and O'Dell, D. H. J. and Parker, N. G.},
  journal = {Phys. Rev. A},
  volume = {93},
  issue = {6},
  pages = {063617},
  numpages = {12},
  year = {2016},
  month = {Jun},
  publisher = {American Physical Society},
  doi = {10.1103/PhysRevA.93.063617},
  url = {https://link.aps.org/doi/10.1103/PhysRevA.93.063617}
}

@article{Pelinovsky2005a,
  title = {{Oscillations of dark solitons in trapped Bose-Einstein condensates}},
  author = {Pelinovsky, Dmitry E. and Frantzeskakis, D. J. and Kevrekidis, P. G.},
  journal = {Phys. Rev. E},
  volume = {72},
  issue = {1},
  pages = {016615},
  numpages = {12},
  year = {2005},
  month = {Jul},
  publisher = {American Physical Society},
  doi = {10.1103/PhysRevE.72.016615},
  url = {https://link.aps.org/doi/10.1103/PhysRevE.72.016615}
}

@article{Pawlowski2015a,
  title={{Dipolar dark solitons}},
  author={Paw{\l}owski, Krzysztof and Rz{\k{a}}{\.z}ewski, Kazimierz},
  journal={New Journal of Physics},
  volume={17},
  number={10},
  pages={105006},
  year={2015},
  publisher={IOP Publishing},
  doi={10.1088/1367-2630/17/10/105006},
  url={https://iopscience.iop.org/article/10.1088/1367-2630/17/10/105006}
}

@article{Scott2012a,
  title={{The decay and collisions of dark solitons in superfluid Fermi gases}},
  author={Scott, RG and Dalfovo, Franco and Pitaevskii, LP and Stringari, Sandro and Fialko, O and Liao, R and Brand, J},
  journal={New Journal of Physics},
  volume={14},
  number={2},
  pages={023044},
  year={2012},
  publisher={IOP Publishing},
  doi={10.1088/1367-2630/14/2/023044},
  url={https://iopscience.iop.org/article/10.1088/1367-2630/14/2/023044}
}

@article{van2018a,
  title={{Dark soliton collisions in superfluid Fermi gases}},
  author={Van Alphen, Wout and Lombardi, Giovanni and Klimin, Sergei N and Tempere, Jacques},
  journal={New Journal of Physics},
  volume={20},
  number={5},
  pages={053052},
  year={2018},
  publisher={IOP Publishing},
  doi={10.1088/1367-2630/aac2a9},
  url={https://iopscience.iop.org/article/10.1088/1367-2630/aac2a9}
}

@article{Jezek2016a,
  title = {{Dark-soliton collisions in a toroidal Bose-Einstein condensate}},
  author = {Jezek, D. M. and Capuzzi, P. and Cataldo, H. M.},
  journal = {Phys. Rev. A},
  volume = {93},
  issue = {2},
  pages = {023601},
  numpages = {11},
  year = {2016},
  month = {Feb},
  publisher = {American Physical Society},
  doi = {10.1103/PhysRevA.93.023601},
  url = {https://link.aps.org/doi/10.1103/PhysRevA.93.023601}
}

@article{Bodo2006a,
  title = {{Vibrational quenching at ultralow energies: Calculations of the ${\mathrm{Li}}_{2}(^{1}\ensuremath{\Sigma}_{g}^{+};\ensuremath{\nu}{\gg}0)+\mathrm{He}$ superelastic scattering cross sections}},
  author = {Bodo, Enrico and Gianturco, Franco A. and Yurtsever, Ersin},
  journal = {Phys. Rev. A},
  volume = {73},
  issue = {5},
  pages = {052715},
  numpages = {7},
  year = {2006},
  month = {May},
  publisher = {American Physical Society},
  doi = {10.1103/PhysRevA.73.052715},
  url = {https://link.aps.org/doi/10.1103/PhysRevA.73.052715}
}

@article{Stellmer2008a,
  title = {{Collisions of Dark Solitons in Elongated Bose-Einstein Condensates}},
  author = {Stellmer, S. and Becker, C. and Soltan-Panahi, P. and Richter, E.-M. and D{\"o}rscher, S. and Baumert, M. and Kronj{\"a}ger, J. and Bongs, K. and Sengstock, K.},
  journal = {Phys. Rev. Lett.},
  volume = {101},
  issue = {12},
  pages = {120406},
  numpages = {4},
  year = {2008},
  month = {Sep},
  publisher = {American Physical Society},
  doi = {10.1103/PhysRevLett.101.120406},
  url = {https://link.aps.org/doi/10.1103/PhysRevLett.101.120406}
}

@article{Manakov1974a,
  title={{On the theory of two-dimensional stationary self-focusing of electromagnetic waves}},
  author={Manakov, Sergei V},
  journal={Soviet Physics-JETP},
  volume={38},
  number={2},
  pages={248--253},
  year={1974}
}

@misc{Matsushita2026a,
  note={A. Matsushita, A. Kanjo, and H. Takeuchi in preparation.}
}

@article{Huh2024a,
  title = {{Universality class of a spinor Bose-Einstein condensate far from equilibrium}},
  author = {Huh, SeungJung and Mukherjee, Koushik and Kwon, Kiryang and Seo, Jihoon and Hur, Junhyeok and Mistakidis, Simeon I and Sadeghpour, Hossein R and Choi, Jae-yoon},
  journal = {Nat. Phys.},
  volume = {20},
  pages = {402--408},
  year = {2024},
  doi = {10.1038/s41567-023-02339-2},
  url = {https://doi.org/10.1038/s41567-023-02339-2}
}

@article{Huh2025a,
  author = {SeungJung Huh and Wooyoung Yun and Gabin Yun and Samgyu Hwang and Kiryang Kwon and Junhyeok Hur and Seungho Lee and Hiromitsu Takeuchi and Se Kwon Kim and Jae-yoon Choi},
  title = {{Stable singular fractional skyrmion spin texture from the quantum Kelvin--Helmholtz instability}},
  journal = {Nature Physics},
  year = {2025},
  volume = {21},
  pages = {1398--1403},
  doi = {10.1038/s41567-025-02982-x},
  url = {https://doi.org/10.1038/s41567-025-02982-x}
}

@article{Kang2019a,
  title = {{Observation of wall-vortex composite defects in a spinor Bose-Einstein condensate}},
  author = {Kang, Seji and Seo, Sang Won and Takeuchi, Hiromitsu and Shin, Yong-il},
  journal = {Phys. Rev. Lett.},
  volume = {122},
  issue = {9},
  pages = {095301},
  year = {2019},
  doi = {10.1103/PhysRevLett.122.095301},
  url = {https://doi.org/10.1103/PhysRevLett.122.095301}
}

@article{Kawaguchi2012a,
  title = {{Spinor Bose-Einstein condensates}},
  author = {Kawaguchi, Y. and Ueda, M.},
  journal = {Phys. Rep.},
  volume = {520},
  pages = {253--381},
  year = {2012},
  doi = {10.1016/j.physrep.2012.07.005},
  url = {https://doi.org/10.1016/j.physrep.2012.07.005}
}

@article{Liu2020a,
  title = {{Phase diagram of solitons in the polar phase of a spin-1 Bose-Einstein condensate}},
  author = {Liu, I-Kang and Gou, Shih-Chuan and Takeuchi, Hiromitsu},
  journal = {Phys. Rev. Research},
  volume = {2},
  issue = {3},
  pages = {033506},
  year = {2020},
  doi = {10.1103/PhysRevResearch.2.033506},
  url = {https://doi.org/10.1103/PhysRevResearch.2.033506}
}

@book{Pitaevskii2016a,
  title = {{Bose-Einstein Condensation and Superfluidity}},
  author = {Pitaevskii, L. and Stringari, S.},
  publisher = {Oxford University Press},
  year = {2016}
}

@article{Takeuchi2022a,
  title = {{Spin-current instability at a magnetic domain wall in a ferromagnetic superfluid: A generation mechanism of eccentric fractional skyrmions}},
  author = {Takeuchi, Hiromitsu},
  journal = {Phys. Rev. A},
  volume = {105},
  issue = {1},
  pages = {013328},
  year = {2022},
  doi = {10.1103/PhysRevA.105.013328},
  url = {https://doi.org/10.1103/PhysRevA.105.013328}
}

@article{Yu2021a,
  title = {{Dark-soliton-like magnetic domain walls in a two-dimensional ferromagnetic superfluid}},
  author = {Yu, Xiaoquan and Blakie, P. B.},
  journal = {Physical Review Research},
  volume = {3},
  pages = {023043},
  year = {2021},
  doi = {10.1103/PhysRevResearch.3.023043},
  url = {https://doi.org/10.1103/PhysRevResearch.3.023043}
}

\clearpage
\section*{Supplemental material}

\setcounter{subsection}{0}
\renewcommand{\thesubsection}{\Alph{subsection}}
\makeatletter
\renewcommand{\p@subsection}{}
\makeatother

\setcounter{equation}{0}
\renewcommand{\theequation}{S\arabic{equation}}

In the Supplemental Material (SM), we explain the details on the theoretical basis of spinor solitons, the numerical methods, and the pseudoparticle model.
This SM includes Movies 1-4 showing the time evolutions of the particle and spin densities presented in the main text.

\subsection{Single spinor solitons in the polar phase of a uniform condensate}
The phase diagram of stationary solitons in the polar (P) phase of spin-1 Bose-Einstein condensates (BECs) has been revealed in Ref.~\cite{Liu2020a}.
We begin with the order parameter as $\vec{\Psi}(x)=[e^{i\theta_{+1}}f_{+1}, e^{i\theta_{0}}f_{0}, e^{i\theta_{-1}}f_{-1}]^T$ with real functions $f_m(x)$ and corresponding phases $\theta_m$.
The soliton solution $\vec{\Psi}=\vec{\Psi}_\mathrm{single}$ is determined by minimizing the soliton tension 
\begin{align}
    \alpha[\vec{\Psi}_\mathrm{single}]
    &=\int dx \, 
     \{ 
     \mathcal{E}(\vec{\Psi}_\mathrm{single}) - \mathcal{E}(\vec{\Psi}_\mathrm{P}) 
     \} \\
    &=\int_{-\infty}^{\infty} dx \, 
      \left[\
      \frac{\hbar^2}{2M}\sum^{1}_{m=-1} f_m^{\prime2}
      + \Omega(\vec{\Psi}_\mathrm{single})
      \right]
\end{align}
with $f_m^\prime=\frac{df_m}{dx}$.
Here, we use the Gross-Pitaevskii (GP) energy density $\mathcal{E}(\vec{\Psi})=(\hbar^2/2M)\sum_m|\partial_x\Psi_m|^2+c_nn^2/2-\mu n+c_s\bm{s}^2/2-ps_z+q(|\Psi_{+1}|^2+|\Psi_{-1}|^2)$~\cite{Kawaguchi2012a}, the ground state $\vec{\Psi}_\mathrm{P}=[0,\sqrt{n_b}e^{i\theta_G},0]^T$ in the P phase, and
\begin{equation}
    \Omega(\vec{\Psi})
    =\frac{c_n}{2}(n-n_b)^2 
      + \frac{c_s}{2}\bm{s}^2
      - ps_z
      + q(f_{+1}^2+f_{-1}^2).
      \label{eq:effective potential}
\end{equation}
Under the boundary conditions $f_m^\prime(\pm\infty)=0$ and $\Omega(\vec{\Psi}(\pm\infty))=0$, we obtain a local relation $\Omega(\vec{\Psi}_\mathrm{single}(x))=\frac{\hbar^2}{2M}\sum_m f_m^{\prime2}$~\cite{Takeuchi2022a}.
Consequently, the soliton tension is represented by the formula 
\begin{equation}
    \alpha[\vec{\Psi}_\mathrm{single}]
    =2\int_{-\infty}^{\infty} dx \, 
     \Omega(\vec{\Psi}_\mathrm{single})
    =\frac{\hbar^2}{M} \sum_{m=-1}^1 
     \int_{-\infty}^{\infty} dx \, f_m^{\prime2}.
     \label{eq:tension}
\end{equation}
Note that only the region near the soliton core, where the wave function varies spatially, contributes to this integral.

We assume the dark component $f_0=\sqrt{n_b}f_D$ and the bright components $f_{+1}=f_{-1}=\sqrt{n_b}f_B$ in the absence of $p$.
Introducing $\theta_G=(\theta_{+1}+\theta_{-1})/2$, $\eta=\theta_0-(\theta_{+1}+\theta_{-1})/2$, and $\varphi=(\theta_{-1}-\theta_{+1})/2$ yields $\vec{\Psi}_\mathrm{single}(x)=\sqrt{n_b}e^{i\theta_G}[e^{-i\varphi}f_B, e^{i\eta}f_D, e^{i\varphi}f_B]^T$.
Equation~\eqref{eq:effective potential} includes $\bm{s}^2=4\mathrm{Re}[f_{+1}f_0^2f_{-1}e^{2i\eta}]+2f_0^2(f_{+1}^2+f_{-1}^2)+(f_{+1}^2-f_{-1}^2)^2=4n_b^2f_D^2f_B^2[\cos(2\eta)+1]$, indicating that the soliton tension depends on $\eta$.
On the other hand, $\theta_G$ and $\varphi$ are irrelevant to the soliton tension.

According to Ref.~\cite{Liu2020a}, for $\eta=l\pi$ with integer $l$, we obtain a broken-axisymmetry (BA) core soliton $\vec{\Psi}_\mathrm{single}=\vec{\Psi}_\mathrm{BA}$, 
\begin{equation}
    \vec{\Psi}_\mathrm{BA}(x)
    =\sqrt{n_b} e^{i\theta_G} 
     \begin{bmatrix}
         e^{-i\varphi}f_B \\ 
         \pm f_D \\ 
         e^{i\varphi}f_B
     \end{bmatrix}
\end{equation}
with the spin density 
\begin{equation}
    \bm{s}
    =\pm n_b
     \begin{bmatrix}
         2\sqrt{2}f_Df_B\cos\varphi \\
         2\sqrt{2}f_Df_B\sin\varphi \\
         0
     \end{bmatrix}.
\end{equation}
This solution corresponds to Eq.~\eqref{eq:single soliton} for $\eta=0$.
The phase $\varphi$ denotes the rotation angle of $\bm{s}$ about the quantization axis.
Near the soliton core, there are the easy-plane ferromagnetic-spin order $\bm{s}\perp\hat{\bm{z}}$ with a unit vector $\hat{\bm{z}}$ in the $z$-direction, while $\bm{s}=0$ far from the core.

For $\eta=(l+1/2)\pi$, we obtain an antiferromagnetic (AF) core soliton $\vec{\Psi}_\mathrm{single}=\vec{\Psi}_\mathrm{AF}$, 
\begin{equation}
    \vec{\Psi}_\mathrm{AF}(x)
    =\sqrt{n_b} e^{i\theta_G} 
     \begin{bmatrix}
         e^{-i\varphi}f_B \\ 
         \pm i f_D \\ 
         e^{i\varphi}f_B
     \end{bmatrix}
\end{equation}
with the spin density $\bm{s}=0$.
This solution corresponds to Eq.~\eqref{eq:single soliton} for $\eta=\pi/2$.
Then, the order parameter can be described in the Cartesian representation~\cite{Ohmi1998a} as $\bm{\Psi}_\mathrm{AF}(x)=e^{i\Theta}\bm{d}$ with a phase $\Theta=\theta_G+\pi/2$ and a real vector, called a pseudo-director,  
\begin{equation}
    \bm{d}=
    \sqrt{n}_b
    \begin{bmatrix}
        \sqrt{2}f_B\cos(\varphi-\pi/2) \\
        \sqrt{2}f_B\sin(\varphi-\pi/2) \\ 
        \pm f_D
    \end{bmatrix}.
\end{equation}
Here, $\varphi$ denotes the rotation angle of $\bm{d}$ about the $z$-axis.
At the center of the soliton ($x=0$), $f_D=0$ and $f_B\neq0$ yield the easy-plane nematic-spin order $\bm{d}\perp\hat{\bm{z}}$.
In the region far from the center, $f_D\neq0$ and $f_B\approx0$ yield the easy-axis nematic-spin order $\bm{d}\parallel\hat{\bm{z}}$.

We mention exact solutions of BA-core and AF-core solitons.
As can be readily verified by substitution into Eqs.~\eqref{eq:GPE1} and \eqref{eq:GPE2}, $f_D(x)=\tanh(\sqrt{2}x/\xi_q)$ and $f_B(x)=(1/2-q/\mu)^{1/2}\mathrm{sech}(\sqrt{2}x/\xi_q) \ (0<q/\mu\leq1/2)$ constitute an exact stationary solution of a BA-core soliton for $c_s=0$ and an AF-core soliton for arbitrary $c_s$ with longitudinal-spin bending length or Zeeman length $\xi_q=\hbar/\sqrt{Mq}$.
These solutions are described within the Manakov model~\cite{Manakov1974a,Kevrekidis2016a}, and the details of the derivation are provided in our on-going work~\cite{Matsushita2026a}.
By substituting these solutions into Eq.~\eqref{eq:tension}, we obtain 
\begin{equation}
    \alpha
    =\frac{4}{3}\mu n_b\xi 
     \left( 2\frac{q}{\mu} \right)^{1/2}
     \left( \frac{3}{2} - \frac{q}{\mu} \right).
\end{equation}
This is consistent with the energy of a normal core soliton (dark soliton) $\alpha=(4/3)\mu n_b\xi$~\cite{Pitaevskii2016a} at $q/\mu=1/2$.

\begin{figure*}[t]
\centering
\includegraphics[width=1.0\linewidth]{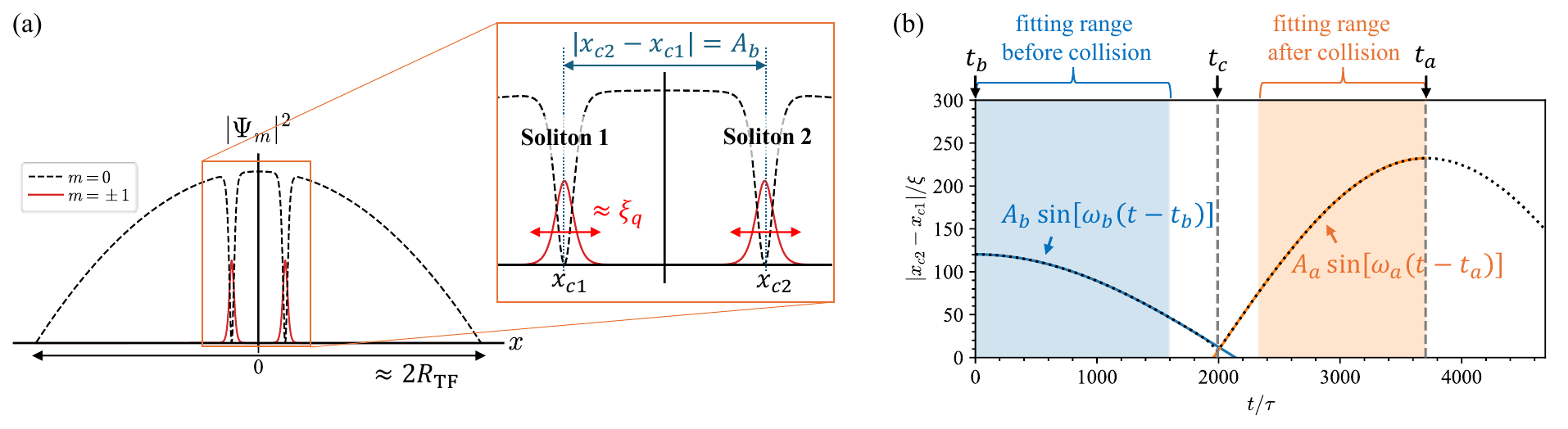}
\caption{
(a) Schematic of the initial state with a pair of spinor solitons in a harmonically-trapped condensate.
In the case of BA-core and AF-core solitons, the density profiles for $m=\pm1$ (red curve) are the same.
(b) Trajectory of the soliton separation $|x_{c2}-x_{c1}|$ (black dotted curve) for $\Delta\varphi=\pi$ and $q/\mu=0.04$.
The blue and orange solid curves are the fitting functions $A_b\sin[\omega_b(t-t_b)]$ and $A_a\sin[\omega_a(t-t_a)]$, respectively.
The colored regions represent the fitting ranges $t_b\leq t\leq t_b+0.8\times(t_c-t_b)$ (blue) and $t_a-0.8\times(t_a-t_c)\leq t\leq t_a$ (orange).
Corresponding time evolutions of the particle density $|\Psi_0|^2$ and spin density $s_x$ are shown in Fig.~\ref{fig:FIG3}(b) and Fig.~\ref{fig:FIG4}(d), respectively.
}
\label{fig:FIG5}
\end{figure*}

\subsection{Pair of BA-core or AF-core solitons}
In a uniform condensate, the ansatz $\vec{\Psi}_\mathrm{pair}$ for pairs of localized BA-core and AF-core solitons are given by Eq.~\eqref{eq:soliton pair}.
Here, we assume that the soliton separation $|x_{c2}-x_{c1}|$ is much larger than their core sizes $\approx\xi_q$.
Then, the wave functions do not overlap between the two solitons, so they can be regarded as independent.
At the vicinity of $x=x_{c1}$, {\it i.e.}, $|\zeta_1| \ll |x_{c2}-x_{c1}|$, the ansatz reduces to 
\begin{align}
    \vec{\Psi}_\mathrm{pair}(x)
    &\approx \vec{\Psi}_\mathrm{single}(\zeta_1) \notag \\
    &=\sqrt{n_b}
     \begin{bmatrix}
         f_B(\zeta_1) \\ 
         e^{i\eta} f_D(\zeta_1) \\ 
         f_B(\zeta_1)
     \end{bmatrix} \ \  
     \begin{pmatrix}
         \eta=0:\ \mathrm{BA} \\
         \eta=\frac{\pi}{2}:\ \mathrm{AF}
     \end{pmatrix}
     \label{eq:soliton 1}
\end{align}
with $\zeta_2\approx |x_{c2}-x_{c1}| \gg \xi_q$, $f_D(\zeta_2)\approx1$, and $f_B(\zeta_2)\approx0$.
At the vicinity of $x=x_{c2}$, {\it i.e.}, $|\zeta_2| \ll |x_{c2}-x_{c1}|$, the ansatz reduces to 
\begin{align}
    \vec{\Psi}_\mathrm{pair}(x)
    &\approx \vec{\Psi}_\mathrm{single}(\zeta_2) \notag \\
    &=\sqrt{n_b}
     \begin{bmatrix}
         e^{-i\Delta\varphi} f_B(\zeta_2) \\ 
         e^{i\eta} f_D(\zeta_2) \\ 
         e^{i\Delta\varphi} f_B(\zeta_2)
     \end{bmatrix} \ \  
     \begin{pmatrix}
         \eta=0:\ \mathrm{BA} \\
         \eta=\frac{\pi}{2}:\ \mathrm{AF}
     \end{pmatrix}
     \label{eq:soliton 2}
\end{align}
with $\zeta_1\approx |x_{c2}-x_{c1}| \gg \xi_q$, $f_D(\zeta_1)\approx1$, and $f_B(\zeta_1)\approx0$.
Here, $\Delta\varphi$ corresponds to the difference of $\varphi$ between the solitons 1 and 2, and irrelevant to the total energy.

In the main text, we focus on two values of the rotation angles: $\Delta\varphi=0$ and $\Delta\varphi=\pi$.
In these cases, a ferromagnetic core with $s_z\neq0$ cannot emerge during the collision dynamics.
From Eq.~\eqref{eq:soliton pair}, we obtain $\Psi_{+1}(x)=\Psi_{-1}(x)$ for both $\Delta\varphi=0$ and $\pi$.
Therefore, $s_z(x)=|\Psi_{+1}|^2-|\Psi_{-1}|^2=0$ holds in the entire range of $x$.
Since the GP equations~\eqref{eq:GPE1} and \eqref{eq:GPE2} are invariant under the exchange of the $m=+1$ and $m=-1$ components, the initial condition $\Psi_{+1}(x,t=0)=\Psi_{-1}(x,t=0)$ ensures that $s_z(x,t)=|\Psi_{+1}|^2-|\Psi_{-1}|^2=0$ at all times.
As shown below, our system satisfies this initial condition.
As a result, for $\Delta\varphi=0$ and $\pi$ it is sufficient to consider only BA-core and AF-core as the core structures of spinor solitons.

\subsection{Numerical methods}
We explain the numerical methods employed in this study. 
All simulations are performed by rescaling length, time, and wave function with $\xi=\hbar/\sqrt{M\mu}$, $\tau=\hbar/\mu$, and $\sqrt{n_b}$, respectively.

The time evolution of $\vec{\Psi}(x,t)$ is described by the GP equations [Eqs.~\eqref{eq:GPE1} and \eqref{eq:GPE2}].
To calculate these equations numerically, we descretize position and time as $x\to x_j\equiv-L_x/2+(j-1/2)\Delta x \ (j=0,1,\cdots,N_x+1)$ and $t\to t_k\equiv k\Delta t \ (k=0,1,2,\cdots)$, respectively.
Here, we introduce $N_x=4096$, $\Delta x=0.25\xi$, $L_x=N_x\Delta x=1024\xi$, and $\Delta t=0.025(\Delta x/\xi)^2\tau$.
The spatial derivatives of $\Psi_m$ are computed using the central difference approximation $\partial_x^2\Psi_m(x,t)\to(\Delta x)^{-2}[\Psi_m(x_{j-1},t_k)-2\Psi(x_j,t_k)+\Psi(x_{j+1},t_k)]$.
We consider a harmonic potential $V_\mathrm{ext}(x)=M\omega_\mathrm{trap}^2x^2/2$ with $\omega_\mathrm{trap}=(\sqrt{2}/500)\tau^{-1}$, yielding the Thomas-Fermi (TF) radius $R_\mathrm{TF}=\sqrt{2\mu/M\omega_\mathrm{trap}^2}=500\xi$.

To obtain the initial states shown schematically in Fig.~\ref{fig:FIG5}(a), we solve the imaginary time propagation of Eqs.~\eqref{eq:GPE1} and \eqref{eq:GPE2} by using the steepest descent method.
We introduce the imaginary time $\bar{t}_k=k\Delta\bar{t}\equiv k\times i\Delta t$ and calculate the time evolutions $\Psi_m(x_j,\bar{t}_{k+1})=\Psi_m(x_j,\bar{t}_k)-\hbar^{-1}\Delta\bar{t}\frac{\delta \mathcal{E}}{\delta\Psi_m^*}(x_j,\bar{t}_k)$.
At the first step ($k=0$), the trial functions are given by $\vec{\Psi}(x_j,\bar{t}_0)=\vec{\Psi}_\mathrm{pair}(x_j)$ with Eq.~\eqref{eq:soliton pair}, where the prefactor $\sqrt{n_b}$ is replaced by $\sqrt{n_\mathrm{TF}(x_j)}$ with the TF density profile $n_\mathrm{TF}(x) = \mathrm{max}[0,n_b(1-x^2/R_\mathrm{TF}^2)]$.
To fix the positions of the core centers at $x_{c1}(0)=x_{1808}=-A_b/2$ and $x_{c2}(0)=x_{2289}=A_b/2$ with $A_b=120.25\xi$, we impose the conditions for the dark component $m=0$ as $\Psi_0(x_{1808},\bar{t}_k)=\Psi_0(x_{2289},\bar{t}_k)=0$ during the evolutions.
We continue to the temporal steps until the differences $|\Psi_m(x_j,\bar{t}_{k+1})-\Psi_m(x_j,\bar{t}_k)|$ converge within the double-precision accuracy.
After the finial step of the iteration, we regard $\Psi_m(x_j,\bar{t}_{k+1})$ as the initial states $\Psi_m(x_j,t_{0}=0)$ of the real time propagation. 
The spatio-temporal evolutions of $\vec{\Psi}(x,t)$, are obtained by calculating $\Psi_m(x_j,t_{k+1})=\Psi_m(x_j,t_k)+(i\hbar)^{-1}\Delta t\frac{\delta \mathcal{E}}{\delta\Psi_m^*}(x_j,t_k)$.

We note the parameter ranges of the quadratic Zeeman shift $q$ and the rotation angle $\Delta\varphi$.
Our work assumes two relations for the length scale.
First, to investigate collisions between two localized solitons, we consider a large soliton separation relative to the core size: $\xi_q\ll|x_{c2}(0)-x_{c1}(0)|=A_b=120.25\xi$.
Second, to explore the essential physics underlying collisions of well-defined BA-core or AF-core solitons, we consider a sufficiently small $\omega_\mathrm{trap}$ to keep the condensate much larger than the soliton separation: $|x_{c2}(0)-x_{c1}(0)|\ll2R_\mathrm{TF}=1000\xi$.
From the former assumption, we set $q/\mu\in[0.04,0.4]$ to hold $\xi_q/\xi=(q/\mu)^{-1/2}\leq5$. 
Furthermore, to describe our spin-1 system, we consider $\Delta\varphi\in(-\pi,\pi]$, contrary to $\Delta\varphi\in(-\pi/2,\pi/2]$ in the pseudospin $1/2$ representation~\cite{Lannig2020a}.

\subsection{Trajectory of the core centers}
The positions $x=x_{c1}(t)$ and $x_{c2}(t)$ of the core centers are numerically extracted from the density dip of the dark component $m=0$ by quadratic interpolation using three data $(x_{j-1},|\Psi_0(x_{j-1},t_k)|^2)$, $(x_{j},|\Psi_0(x_{j},t_k)|^2)$, and $(x_{j+1},|\Psi_0(x_{j+1},t_k)|^2)$.
Since the center of mass of the condensate remains at rest, we focus on the soliton separation $|x_{c2}(t)-x_{c1}(t)|$, as shown in Fig.~\ref{fig:FIG5}(b).
We define the collision time $t_c$ at which $|x_{c2}(t)-x_{c1}(t)|$ takes a minimum value.

To calculate the coefficient of restitution $e=V_a/V_b$, we need the speeds $V_b=A_b\omega_b$ and $V_a=A_a\omega_a$ following the below procedure.
According to Refs.~\cite{Frantzeskakis2010a,Busch2000a}, the motion of solitons in a harmonically-trapped condensate can be described as that of pseudoparticles in a harmonic potential.
Therefore, the soliton separation $|x_{c2}(t)-x_{c1}(t)|$ is consider to be well fitted by the sinusoidal function $A_b\sin[\omega_b(t-t_b)]$ before collision ($t<t_c$) and $A_a\sin[\omega_a(t-t_a)]$ after collision ($t>t_c$).
Here, $A_b=120.25\xi$ and $t_b=0$ are the fixed values, and $A_a$ and $t_a$ are determined by the maximum value $A_a=|x_{c2}(t_a)-x_{c1}(t_a)|$ for $t>t_c$.
According to Ref.~\cite{Panagos2026a}, effective repulsive or attractive interactions arise between solitons when they are close to each other, leading to deviations of their trajectories from sinusoidal curves. 
By taking this into account, we restrict the fitting ranges to $t_b\leq t\leq t_b+0.8\times(t_c-t_b)$ and $t_a-0.8\times(t_a-t_c)\leq t\leq t_a$ before and after collision, respectively.
As shown in Fig.~\ref{fig:FIG5}(b), the fitting functions are in good agreement with the numerical data.

\begin{figure}[t]
\centering
\includegraphics[width=1.0\columnwidth]{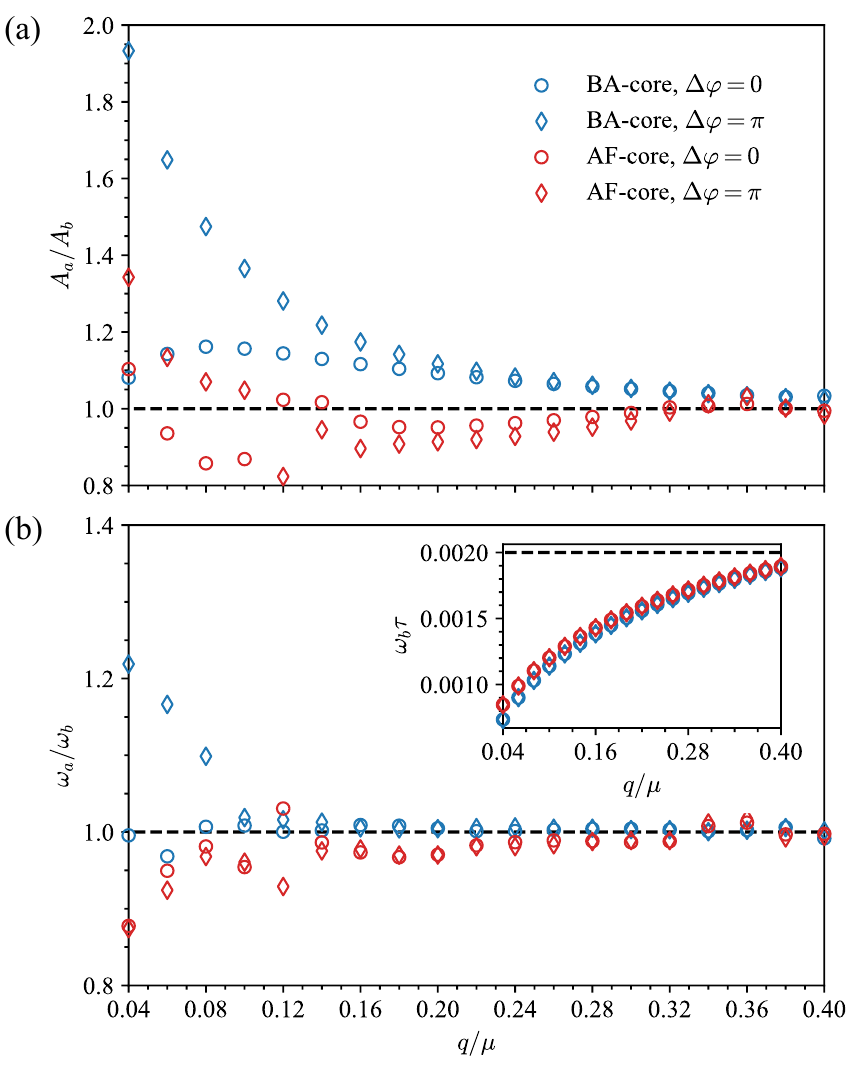}
\caption{
The $q$ dependence of the ratios (a) $A_a/A_b$ of amplitudes and (b) $\omega_a/\omega_b$ of frequencies. 
Black dashed lines are shown as guidelines.
In all the simulations, $A_b=120.25\xi$ is fixed.
The inset in (b) shows the $q$ dependence of $\omega_b$.
The frequency $\omega_\mathrm{trap}/\sqrt{2}$ (black dashed line) corresponds to that for a dark soliton in scalar BECs~\cite{Frantzeskakis2010a,Busch2000a}.
}
\label{fig:FIG6}
\end{figure}

In Fig.~\ref{fig:FIG6}, we present the $q$ dependence of the ratios $A_a/A_b$ of amplitudes and $\omega_a/\omega_b$ of frequencies for the four configurations.
We note that the values of $\omega_b$ and $V_b=A_b\omega_b$ are nearly equal for $\Delta\varphi=0$ and $\pi$ [see the inset in Fig.~\ref{fig:FIG6}(b)].

\subsection{Formulation of the pseudoparticle model}
We explain the derivation of Eq.~\eqref{eq:model1}. 
Since our system is nondissipative, the total energy $E_\mathrm{tot}\equiv E[\vec{\Psi}(x,0)]$ is conserved during the time evolution.
Here, $E_\mathrm{tot}$ is decomposed as follows:
\begin{align}
    E_\mathrm{tot}
    &=(E_\mathrm{tot}-E_\mathrm{GS}) 
     - (E[\vec{\Psi}_\mathrm{pair}]-E[\vec{\Psi}_\mathrm{P}]) \notag \\
    &\quad + (E[\vec{\Psi}_\mathrm{pair}]-E[\vec{\Psi}_\mathrm{P}])
     + E_\mathrm{GS},
     \label{eq:decomposition}
\end{align}
where $E_\mathrm{GS}$ is the ground state energy in a trapped system.
The third term is regarded as the tension of the two solitons.
Using Eqs.~\eqref{eq:tension}, \eqref{eq:soliton 1}, and \eqref{eq:soliton 2} yields
\begin{align}
    E[\vec{\Psi}_\mathrm{pair}]-E[\vec{\Psi}_\mathrm{P}]
    &=\int_{-\infty}^{0} dx \, 
     \{
     \mathcal{E}(\vec{\Psi}_\mathrm{single}(\zeta_1)) - \mathcal{E}(\vec{\Psi}_\mathrm{P})
     \} \notag \\ 
     &\quad + \int_{0}^{\infty} dx \, 
     \{
     \mathcal{E}(\vec{\Psi}_\mathrm{single}(\zeta_2)) - \mathcal{E}(\vec{\Psi}_\mathrm{P})
     \} \notag \\
    &=\alpha_1 + \alpha_2
\end{align}
with the soliton tensions $\alpha_1\equiv \alpha[\vec{\Psi}_\mathrm{single}(\zeta_1)]$ and $\alpha_2\equiv \alpha[\vec{\Psi}_\mathrm{single}(\zeta_2)]$.
Here, we use the assumption $|x_{c1}(0)|=|x_{c2}(0)|=A_b/2\gg\xi_q$ and calculate the soliton tensions independently.
These energies are constants determined by the soliton type and can thus be regarded as the internal energies of pseudoparticles localized at $x=x_{c1}$ and $x=x_{c2}$.
In Eq.~\eqref{eq:decomposition}, $E_\mathrm{tot}-E_\mathrm{GS}$ and $E[\vec{\Psi}_\mathrm{pair}]-E[\vec{\Psi}_\mathrm{P}]$ correspond to the excess energies in the presence of a pair of the solitons in trapped and uniform systems, respectively.
Therefore, the first two terms are interpreted as the sum of the mechanical energies of the two pseudoparticle driven by a harmonic potential.
Introducing the kinetic energy $\mathcal{K}_i(t)$ and the potential energy $\mathcal{V}_i(t)$ of the $i$th pseudoparticle ($i=1,2$), we finally obtain Eq.~\eqref{eq:model1}.


\end{document}